\documentclass[runningheads]{llncs}

\newcommand{\figsize}[2]{#2}

\usepackage[T1]{fontenc}
\usepackage{microtype}

\usepackage[american]{babel}
\usepackage{listings}
\usepackage{placeins}
\usepackage{graphicx}
\usepackage{color}
\usepackage{hyperref}
\expandafter\def\expandafter\UrlBreaks\expandafter{\UrlBreaks\do\-}
\usepackage{epstopdf}
\usepackage[labelfont=bf,labelsep=period]{caption}
\DeclareCaptionFont{eightpt}{\fontsize{8}{9.6}\selectfont}
\usepackage{subcaption}
\usepackage[table, dvipsnames, xcdraw]{xcolor}
\usepackage{longtable}
\usepackage{booktabs}
\usepackage{tabularx}
\usepackage[group-separator={,}, group-minimum-digits=4]{siunitx}
\usepackage{xspace}
\usepackage{array}
\usepackage[normalem]{ulem}
\useunder{\uline}{\ul}{}
\usepackage{orcidlink}
\usepackage{multirow}
\usepackage{float}
\usepackage{enumitem}
\usepackage{makecell}

\usepackage{diagbox}
\usepackage{amsmath}
\usepackage{amssymb}

\usepackage{mathtools, nccmath}
\usepackage{wrapfig}

\graphicspath{{figs/}}

\usepackage{fnpos}
\makeFNbelow

\newcommand{\owncite}[1]{\cite{#1}}

\newcommand{\figbase}{https://github.com/FuldaHPC/tool-evahpx/blob/main/docs/papers/wamta27}
\DeclareRobustCommand{\figlink}[2][Full resolution]{\href{\figbase/#2.png}{#1}}
\newcommand{\fullres}[1]{\space\figlink{#1}.}

\usepackage{tikz}
\usetikzlibrary{arrows.meta, patterns, positioning}
\definecolor{ehwait}{HTML}{8D8D8D}
\definecolor{ehprepare}{HTML}{FB8C00}
\definecolor{ehmpi}{HTML}{4FC3F7}
\definecolor{ehsend}{HTML}{00FF00}
\definecolor{ehopen}{HTML}{0B3A0B}
\definecolor{ehrecv}{HTML}{FF0000}
\definecolor{ehpick}{HTML}{FFB74D}
\definecolor{ehaction}{HTML}{FFE082}
\definecolor{ehparent}{HTML}{C98A5E}
\definecolor{ehgold}{HTML}{FFD600}

\begin{document}

\title{Behind the Task Abstraction:
Visualizing How HPX Parcels Become MPI Messages}

\titlerunning{Behind the Task Abstraction}

  \authorrunning{A.-L. Roth et al.}
  \author{
    Anna-Lena Roth\,\inst{1}\,\orcidlink{0000-0002-6463-3486}
    \and
    Mia Reitz\,\inst{2}\,\orcidlink{0009-0000-6188-3693}
    \and
    Hartmut Kaiser\,\inst{3}\,\orcidlink{0000-0002-8712-2806}
    \and
    Jonas Posner\,\inst{1}\,\orcidlink{0000-0002-6491-1626}
  }
  \institute{
    Fulda University of Applied Sciences, Fulda, Germany\\
    \email{\{anna-lena.roth,jonas.posner\}@cs.hs-fulda.de}
    \and
    University of Kassel, Kassel, Germany\\
    \email{mia.reitz@uni-kassel.de}
    \and
    Louisiana State University, Baton Rouge, LA, USA\\
    \email{hkaiser@lsu.edu}
  }
  \hypersetup{
    pdftitle={{Behind the Task Abstraction: Visualizing How HPX Parcels Become MPI Messages}},
    pdfsubject={WAMTA27},
    pdfauthor={Anna-Lena Roth, Mia Reitz, Hartmut Kaiser, and Jonas Posner},
    pdfkeywords={Asynchronous Many-Task Runtimes, HPX, MPI, EduMPI, EvaHPX, Collective Operations, Visualization}
  }

\maketitle
\setcounter{footnote}{0}
\interfootnotelinepenalty=10000

\begin{abstract}
In Asynchronous Many-Task (AMT) runtimes such as HPX, programmers express parallelism as tasks, which the runtime schedules on a cluster.
HPX invokes remote functions by sending \emph{parcels} through a \emph{parcelport}, for example the MPI parcelport, which turns them into MPI messages.
Behind this task abstraction, communication is hidden from the programmer.
When a program scales poorly, it is unclear whether time is lost in HPX or MPI.
Task-level tracers show tasks but no MPI messages, and MPI tracers cannot tell which parcel a message belongs to.

We present \emph{Exploration, Visualization \& Analysis HPX (EvaHPX)}, an open-source tool for visualizing how HPX parcels become MPI messages.
It links parcels to the MPI messages that carry them, splits the time of each parcel into HPX and MPI, and shows critical paths in timelines, trees, and a 3D view of the cluster.
EvaHPX combines a parcel log in HPX with EduMPI, an Open MPI fork that records MPI communication inside the library, which we extend to multithreaded AMT runtimes.

On the flat collectives of HPX and the hierarchical ones added in version 2.0.0, EvaHPX reveals that the flat broadcast loses its time waiting at the root, not in MPI, and with many localities per node is four to eight times slower than the hierarchical one.
It also uncovers a \SI{3}{ms} delay inside MPI that the critical path alone attributes to HPX.
EvaHPX supports AMT runtime developers in analyzing the boundary between HPX and MPI, and users in tuning programs without explicit messages.

\end{abstract}
\sloppy

\section{Introduction}
\label{sec:introduction}

In Asynchronous Many-Task (AMT) runtimes such as High Performance ParalleX (HPX)~\cite{kaiser2020hpx}, Charm++~\cite{kale1993charm}, or Legion~\cite{bauer2012legion}, programmers need not specify parallelism and communication explicitly~\cite{schuchart2026amtsurvey}.
Instead, they define tasks and their dependencies, and the runtime decides when the tasks execute.
It also moves their data between the nodes of a cluster, and some AMT runtimes even decide where the tasks run.
This lets them overlap communication with computation and balance the load, which benefits irregular and dynamic applications that would need much programming effort with the Message Passing Interface (MPI)~\cite{schuchart2026amtsurvey}.

HPX refers to each process as a \emph{locality}, with its own memory and several worker threads that run tasks.
A function that a task calls on another locality is an \emph{action}, and HPX sends the call and its arguments as a \emph{parcel}.
Parcels travel through a \emph{parcelport}, available for several transports, such as TCP, the Lightweight Communication Interface (LCI), and MPI.
We examine the MPI parcelport, as MPI is a well-established transport of AMT runtimes~\cite{schuchart2026amtsurvey}.
\emph{Collectives}, such as a broadcast or a reduction, involve a group of localities.
HPX organizes them in a \emph{communicator} and builds them from parcels instead of using MPI collectives.

Leaving communication to the AMT runtime reduces the programming effort but hides it from the programmer.
When a program performs or scales poorly, it is unclear whether the time is lost in the AMT runtime (waiting for data, scheduling, preparing a message), in the organization of the communication (for example, a single locality serving all others), or in the transport below.
Even AMT runtime developers can hardly tell what happens on a cluster.

Tracing tools provide such insight, but each sees only one side.
Those for AMT runtimes, such as the Tracy integration of HPX~\cite{dobhal2026hpxtracy}, show tasks and threads but not the MPI messages behind the parcels.
MPI tracers such as Score-P~\cite{feld2026scorep} record MPI messages but cannot tell which parcel a message carries.

To close this gap, we present \emph{Exploration, Visualization \& Analysis HPX (EvaHPX)}, a visualization tool that links parcels to the MPI messages that carry them and splits the time of each parcel into HPX and MPI, including the critical path.
EvaHPX builds on the visualization concepts of EduMPI Suite~\owncite{roth2026interactive}, which records MPI communication inside an Open MPI fork (EduMPI), shows it on the nodes and cores of a cluster, and reveals the point-to-point messages behind collectives~\owncite{roth2025collectives}.
EvaHPX reads data from EduMPI, which thus sees the messages of an unmodified parcelport, and from a parcel log that we add to HPX as a source patch.
We extend EduMPI to multithreaded AMT runtimes and record when nonblocking operations complete, which separates MPI from HPX time.

Although EvaHPX visualizes arbitrary parcel traffic, we demonstrate it on the collectives of HPX: their regular message patterns suit this kind of view, and HPX~2.0.0~\cite{hpx2026release200}{} recently complemented its flat collectives, in which a single root serves all localities, with hierarchical ones that distribute this work over a tree~\cite{strack2026hierarchical}.
EvaHPX shows how both variants differ in their messages within and across nodes and where each spends its time.
EvaHPX targets AMT runtime developers, who analyze the interface to the transport, and users, who tune programs that contain no explicit messages.

This paper makes the following contributions:
\begin{itemize}
  \item an extension of EduMPI to multithreaded AMT runtimes, which records the MPI messages for EvaHPX (Section~\ref{sec:extension}),
  \item EvaHPX, an open-source visualization tool\footnote{{\scriptsize\url{https://github.com/FuldaHPC/tool-evahpx}}} that links parcels to their MPI messages and splits their time into HPX and MPI (Section~\ref{sec:evahpx}), and
  \item a demonstration on flat and hierarchical HPX collectives (Sections~\ref{sec:evahpx} and~\ref{sec:collectives}).
\end{itemize}
Section~\ref{sec:relatedwork} discusses related work, and Section~\ref{sec:extension} extends EduMPI.
Section~\ref{sec:evahpx} explains the HPX broadcast and presents EvaHPX, and Section~\ref{sec:collectives} applies it to the collectives of HPX.
Section~\ref{sec:discussion} discusses the results, and Section~\ref{sec:conclusion} concludes.

\section{Related Work}
\label{sec:relatedwork}
HPX can be built with the Tracy profiler, which shows worker threads and tasks on a timeline~\cite{dobhal2026hpxtracy}.
Since version 2.0.0, HPX also reports the send and the receive of every parcel to Tracy~\cite{hpx2026release200}, and the parcel log of EvaHPX (Section~\ref{sec:approach}) builds on these events.
Tracy, however, records each locality in a separate trace and does not show the MPI messages below the parcels.
APEX~\cite{huck2015apex}, which HPX supports behind the same tracing interface, combines timers with performance counters but links no parcel to its MPI messages.
Yan et al.\ compare the MPI parcelport with one based on LCI~\cite{yan2023lci} and analyze what AMT runtimes need from the communication layer~\cite{yan2025commneeds}, and Strack and Pfl{\"u}ger benchmark the collectives of HPX with a distributed FFT~\cite{strack2025fft}.
They measure how fast the communication is, not where its time is spent.

Other AMT runtimes come with their own performance tools, such as Projections for Charm++, also combined with TAU~\cite{biersdorff2009projections}, or Legion Prof and Legion Spy for Legion~\cite{bauer2012legion}.
They show the tasks of one AMT runtime.
StarVZ~\cite{garciapinto2018starvz} plots the tasks of StarPU-MPI with aggregated MPI activity per node, such as bandwidth and concurrent transfers, and VT~\cite{lifflander2020vt} traces MPI calls through PMPI and shows them with its own events in Projections.
Both see MPI from above, and neither follows a single message through the AMT runtime and its transport.

MPI tools such as Score-P~\cite{feld2026scorep}, Scalasca, or TAU record MPI calls through PMPI.
For HPX, they see the calls of the parcelport but learn of an arrival only when HPX asks MPI, possibly long after the receive completed.
Below MPI, ucTrace links UCX operations to the MPI calls that issued them~\cite{gencer2026uctrace}, but not to an AMT runtime above.
EduMPI instead records inside the MPI library with low overhead and shows the messages inside MPI collectives~\owncite{roth2026interactive,roth2025collectives}.
To the best of our knowledge, EvaHPX is the first tool that links the messages of an AMT runtime to the MPI messages recorded inside the MPI library, splits the time of each message between the AMT runtime and its transport, and shows every message interactively, in trees, and on the nodes of the cluster.

\section{Extending EduMPI to Multithreaded AMT Runtimes}
\label{sec:extension}

We first summarize EduMPI Suite and then describe how we extended EduMPI to AMT runtimes, in which many threads call MPI.

\subsection{EduMPI Suite}
\label{sec:edumpi}

EduMPI Suite consists of three components~\owncite{roth2026interactive}.
\emph{EduMPI} is a fork of Open MPI that records every MPI call inside the library.
Each call fills a small record that is passed through the layers of the library, so that internal information, such as the point-to-point messages behind a collective operation, is recorded as well.
The records go into a ring buffer, from which a monitor thread per process sends them in batches to \emph{EduStore}, a PostgreSQL/TimescaleDB database that also aggregates them per second.
\emph{EduMPI GUI} reads the database and shows the communication in near-real-time, for example as 2D and 3D views of the sends and receives between processes and as a communication matrix.
In earlier work, the recording cost less than 3.8\,\% for the benchmarks used there~\owncite{roth2026interactive}.

Recording inside the MPI library, EduMPI can observe an unmodified AMT runtime on MPI.
Two things were missing, however: EduMPI assumed that one thread per process calls MPI, and it recorded a call only after it had finished.

\subsection{Recording Multithreaded MPI}
\label{sec:amtmode}

EduMPI creates its ring buffer and its monitor thread when a process calls \texttt{MPI\_Init} and assumes that only this thread calls MPI afterwards.
AMT runtimes instead initialize MPI with \texttt{MPI\_Init\_thread} and full thread support, so that many threads call MPI at once and have to share one ring buffer.
HPX, for example, also keeps several receives posted, which stay idle until a message arrives.
We therefore added an \emph{AMT mode} to EduMPI.
\begin{itemize}
  \item \textbf{Multi-producer ring buffer.} All threads of a process share one lock-free ring. A full ring drops and counts records, so recording never blocks.
  \item \textbf{Nonblocking requests.} An \texttt{MPI\_Irecv} is recorded when it completes, not when it is posted, so that idle receives do not block the recording.
  \item \textbf{Complete records.} A receive record holds the received bytes, the real sender of a wildcard receive, the arrival time, and the post time. A send still in flight after \texttt{MPI\_Isend} gets a second record at completion, giving its real duration.
  \item \textbf{Two point-to-point layers.} One shared completion hook serves the UCX and the ob1 layer of Open MPI.
\end{itemize}
The monitor thread still drains the ring in batches, but since the near-real-time view served the teaching purpose of EduMPI Suite and AMT analysis does not need it, the AMT mode writes one file per process instead of the database.
Working below the AMT runtime, the recording is not specific to HPX.
\section{EvaHPX: HPX and MPI on One Timeline}
\label{sec:evahpx}

EvaHPX links two recordings for its viewer, the MPI messages from EduMPI and the parcels from a parcel log in HPX.
We first explain the HPX broadcast, since all views show one, and then present the recording, the views, and the cost.

\subsection{How an HPX Broadcast Works}
\label{sec:hpxbcast}

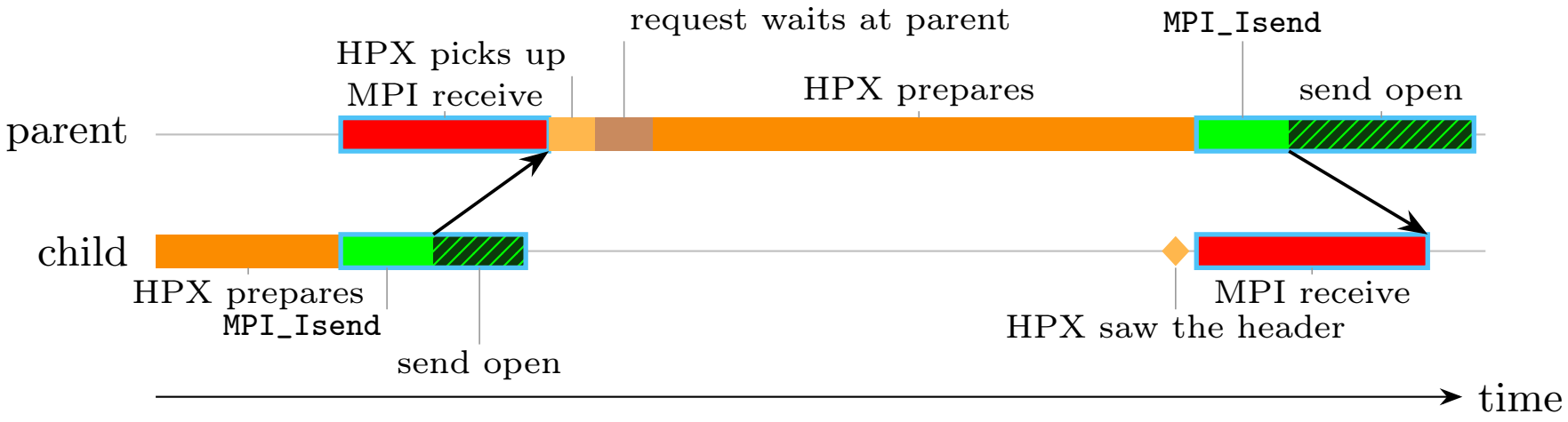
\begin{figure}[!ht]
\centering
\begin{tikzpicture}[x=0.86cm, y=0.62cm, font=\footnotesize, >=Stealth]
  \node[anchor=east] at (-0.1,1.4) {parent};
  \node[anchor=east] at (-0.1,0.0) {child};
  \draw[black!25] (0,1.4) -- (11.5,1.4);
  \draw[black!25] (0,0.0) -- (11.5,0.0);
  \fill[ehprepare] (0.0,-0.2) rectangle (1.6,0.2);
  \fill[ehsend]    (1.6,-0.2) rectangle (2.4,0.2);
  \fill[ehopen]    (2.4,-0.2) rectangle (3.2,0.2);
  \fill[pattern=north east lines, pattern color=ehsend] (2.4,-0.2) rectangle (3.2,0.2);
  \draw[ehmpi, line width=1pt] (1.6,-0.2) rectangle (3.2,0.2);
  \fill[ehrecv]    (1.6,1.2) rectangle (3.4,1.6);
  \draw[ehmpi, line width=1pt] (1.6,1.2) rectangle (3.4,1.6);
  \fill[ehpick]    (3.4,1.2) rectangle (3.8,1.6);
  \fill[ehparent]  (3.8,1.2) rectangle (4.3,1.6);
  \fill[ehprepare] (4.3,1.2) rectangle (9.0,1.6);
  \fill[ehsend]    (9.0,1.2) rectangle (9.8,1.6);
  \fill[ehopen]    (9.8,1.2) rectangle (11.4,1.6);
  \fill[pattern=north east lines, pattern color=ehsend] (9.8,1.2) rectangle (11.4,1.6);
  \draw[ehmpi, line width=1pt] (9.0,1.2) rectangle (11.4,1.6);
  \fill[ehpick] (8.7,0.0) -- (8.82,0.18) -- (8.94,0.0) -- (8.82,-0.18) -- cycle;
  \fill[ehrecv]    (9.0,-0.2) rectangle (11.0,0.2);
  \draw[ehmpi, line width=1pt] (9.0,-0.2) rectangle (11.0,0.2);
  \draw[->, line width=0.7pt] (2.4,0.2) -- (3.4,1.2);
  \draw[->, line width=0.7pt] (9.8,1.2) -- (11.0,0.2);
  \begin{scope}[every node/.style={inner sep=1pt, font=\scriptsize}]
  \foreach \x/\r/\a/\t in {2.5/0/south/MPI receive, 3.6/1/south east/HPX picks up, 4.05/2/south west/request waits at parent,
                           6.6/0/south/HPX prepares, 9.4/2/south/\texttt{MPI\_Isend}, 10.6/0/south/send open} {
    \draw[black!40, line width=0.3pt] (\x,1.6) -- (\x,1.68+0.42*\r);
    \node[anchor=\a] at (\x,1.68+0.42*\r) {\t};
  }
  \foreach \x/\r/\a/\t in {0.8/0/north/HPX prepares, 2.0/1/north east/\texttt{MPI\_Isend}, 2.8/2/north/send open,
                           8.82/1/north/HPX saw the header, 10.0/0/north/MPI receive} {
    \draw[black!40, line width=0.3pt] (\x,-0.2) -- (\x,-0.28-0.42*\r);
    \node[anchor=\a] at (\x,-0.28-0.42*\r) {\t};
  }
  \end{scope}
  \draw[->] (0,-1.75) -- (11.3,-1.75) node[anchor=west] {time};
\end{tikzpicture}
\caption{EvaHPX timeline of one request of a flat broadcast and its data parcel (viewer colors, typical proportions).
The child calls \texttt{broadcast\_from}, which creates the request, and the root calls \texttt{broadcast\_to} before or after the request arrives.
The action of the request lasts until the data parcel exists (\emph{request waits at parent}).
For the data parcel, \emph{HPX prepares} includes the wait at the root (Section~\ref{sec:hpxbcast}).
Blue frames: MPI. Arrows: end of the send call to the data arrival. Diamond: decoded header of a large parcel. Outside a broadcast, the action is yellow.}
\label{fig:stages}
\end{figure}

In HPX, the receivers of a broadcast fetch the data instead of the root pushing it.
The root calls \texttt{broadcast\_to} on a communicator object that lives at the root, and every other locality calls \texttt{broadcast\_from}, a remote call to this object.
Each receiver therefore sends a small \emph{request} to the root and gets a \emph{reply} with the data (Figure~\ref{fig:stages}).
HPX creates the reply right after the request arrives but sends it only when the root and all receivers have checked in, so one late receiver delays all others.
The thread that completes the broadcast then hands the data to one receiver after another, so the last request waits at the root while the root serves all others.
With many receivers, the root thus becomes the bottleneck.
In the hierarchical variant, which version 2.0.0 added~\cite{hpx2026release200}, HPX splits the localities into as many parts as the arity, and each part again.
Each part is led by the root or by its lowest locality, and a leader forwards the data to the leaders of its subparts with a flat broadcast once it has received them.
We call each such forwarding from a parent to a child a \emph{hop}.
With arity 2 and 16 localities, locality~0 sends to 8, 4, 2, and 1, and 8 forwards to 12, 10, and 9.
The tree spreads the replies over several leaders, but the data pass through several hops in a row.

\subsection{Recording and Merge}
\label{sec:approach}

We record the HPX side with a source patch, which the install script applies to one pinned HPX commit shortly after release 2.0.0.\footnote{We plan to integrate the parcel log into HPX.}
The patch adds a parcel log to HPX that records four events per parcel: its creation, the moment HPX notices its send, its receipt and decoding, and the end of its action.
Each locality writes these events to a file, without a connected profiler.
The Tracy integration of HPX~\cite{dobhal2026hpxtracy} offers related events but targets the interactive analysis of tasks.
In our benchmark, a worst case that only communicates, a capture connected to every locality made a broadcast ten to fifteen times slower, whereas Tracy without a capture cost only 5 to 10\,\%.
On the MPI side, EduMPI records the \texttt{MPI\_Isend} and \texttt{MPI\_Irecv} calls of the MPI parcelport (Section~\ref{sec:amtmode}): call start and end, send completion, and receive post and arrival.

The merge links every parcel to its MPI messages by size, header bytes, and time, including the extra zero-copy messages of large arguments, and prefers no match over a wrong one.
It corrects the time stamps of all nodes with clock offsets measured before the run, groups collectives by action name, and cuts all other traffic into bursts at pauses.
The result is a \emph{run file} with one row per parcel and the node of every locality.
In the 83 runs of this paper, the merge linked 99.96\,\% of all parcels to an MPI send, at least 99.4\,\% per run.
Almost all of the remaining 0.04\,\% are parcels with several hundred zero-copy messages, which the merge cannot yet assign.
EvaHPX shows such parcels with their HPX events only.

\subsection{Views}
\label{sec:presentation}

EvaHPX splits every parcel into segments between the recorded events (Figure~\ref{fig:stages}): \emph{HPX prepares} lasts from the creation of the parcel to its MPI send call, \emph{MPI} from there to the arrival of the data, \emph{HPX picks up} until HPX has decoded it, and \emph{action runs} until its action is done.
For a request of a broadcast, the action lasts until the reply exists, and EvaHPX shows it as \emph{request waits at parent}.

\begin{figure}[!ht]
\centering
\includegraphics[width=\figsize{0.9\textwidth}{\textwidth}]{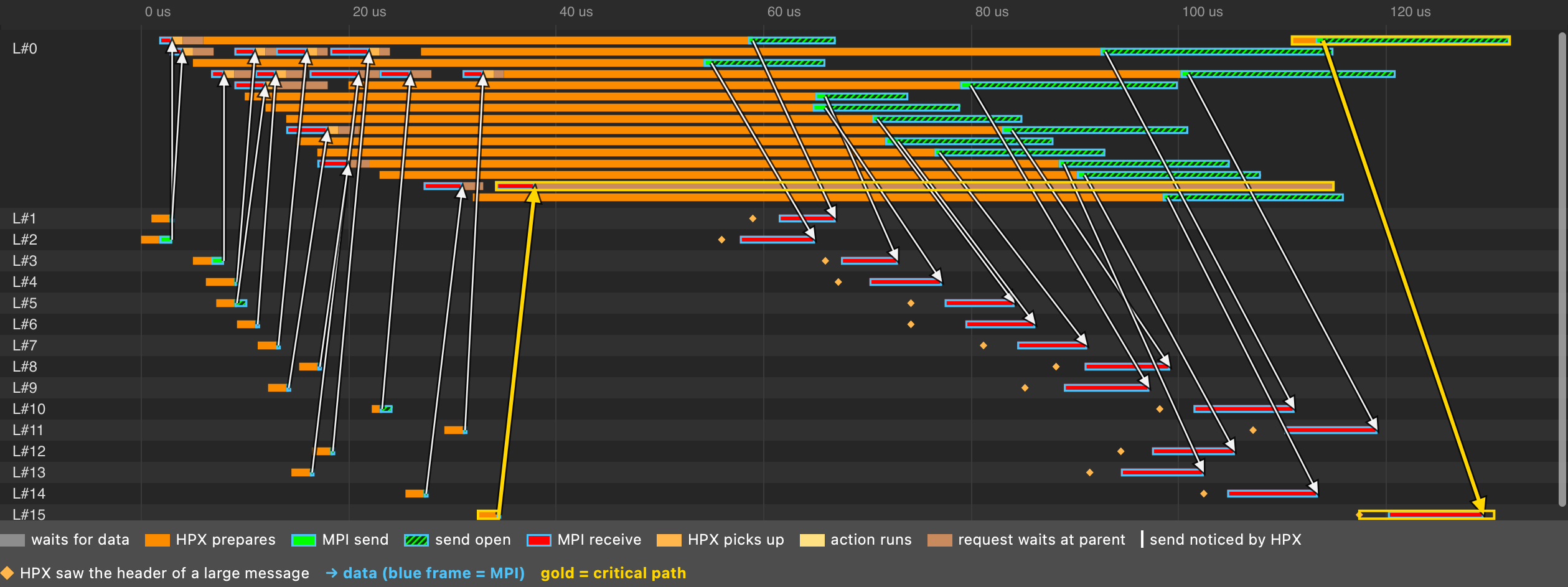}
\caption{EvaHPX: one flat broadcast on Otus (64\,KiB, 16 localities on 4 nodes, broadcast 52 of run~1), by locality. Left arrows: requests to the root. Right arrows: data parcels. Gold: critical path of locality~15 (\SI{97}{\micro\second} of \SI{132}{\micro\second}). Colors as in Fig.~\ref{fig:stages}.\fullres{otus_flat16_timeline}}
\label{fig:flat}
\end{figure}

Since MPI sends without blocking, a send can stay open after its call has returned, which EvaHPX draws as a striped bar.
All examples come from a test program that repeats a \SI{64}{KiB} broadcast on Otus (Section~\ref{sec:setup}).
Figure~\ref{fig:flat} shows a broadcast with the flat communicator.
Each locality has a lane, and arrows connect every send to its receive.
The root, drawn in several rows, receives the requests of all 15 receivers within \SI{38}{\micro\second} and only then sends the data parcels one by one (Section~\ref{sec:hpxbcast}).

EvaHPX can highlight the \emph{critical path}, the chain of messages that decided when a collective ended, and split it into the same segments.
For the flat broadcast of Figure~\ref{fig:flat}, it takes \SI{97}{\micro\second} of \SI{132}{\micro\second}, of which the last request waits \SI{73}{\micro\second} (75\,\%) at the root and MPI takes \SI{20}{\micro\second} (21\,\%).

\begin{figure}[!ht]
\centering
\includegraphics[width=\figsize{0.9\textwidth}{\textwidth}]{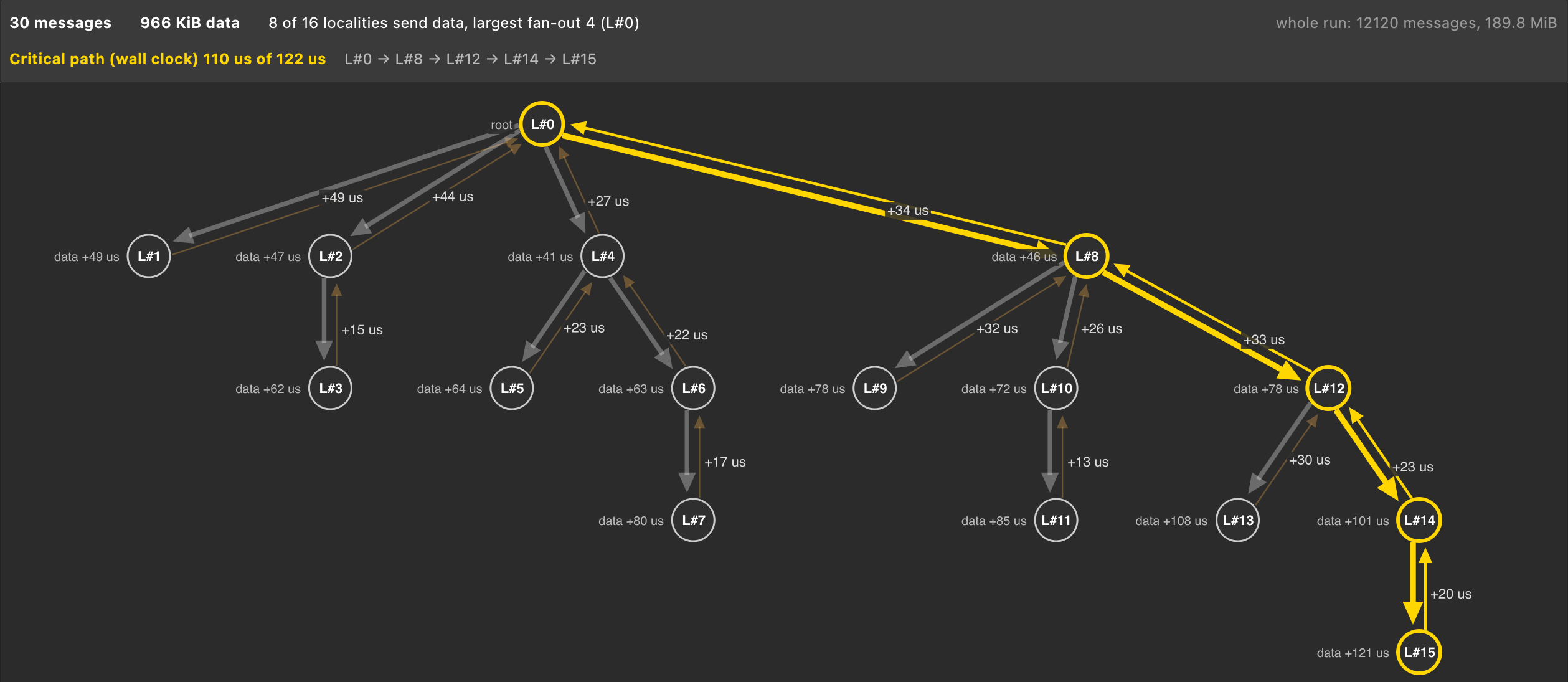}
\caption{EvaHPX: tree view of one hierarchical broadcast on Otus (arity 2, 16 localities on 4 nodes, broadcast 123 of run~1). Thick arrows: data from the parent. Thin arrows: requests to the parent. Numbers: time of each hop and data arrival of each locality. Gold: critical path 0, 8, 12, 14, 15 (\SI{110}{\micro\second} of \SI{122}{\micro\second}).\fullres{otus_hier16_tree}}
\label{fig:tree}
\end{figure}

The tree view of EvaHPX arranges the messages of every collective as a tree of localities, which is a star around the root for a flat collective.
In the hierarchical broadcast of Figure~\ref{fig:tree}, the critical path (gold) takes \SI{110}{\micro\second} of \SI{122}{\micro\second}: \SI{36}{\micro\second} (32\,\%) HPX preparation, \SI{66}{\micro\second} (60\,\%) MPI over four hops, and \SI{7}{\micro\second} (6\,\%) waiting at a parent.
In 53\,\% of the hierarchical broadcasts on 16 localities, the critical path follows the deepest branch, as in Figure~\ref{fig:tree}.
Each figure shows a broadcast close to the median of its run.
All views can also be ordered by message, and EvaHPX names and links the steps of multi-step collectives.

\subsection{3D View with the Nodes of the Cluster}
\label{sec:threed}

\begin{figure}[!b]
\centering
\begin{subfigure}[t]{\figsize{0.42}{0.49}\textwidth}
  \centering
  \includegraphics[width=\textwidth]{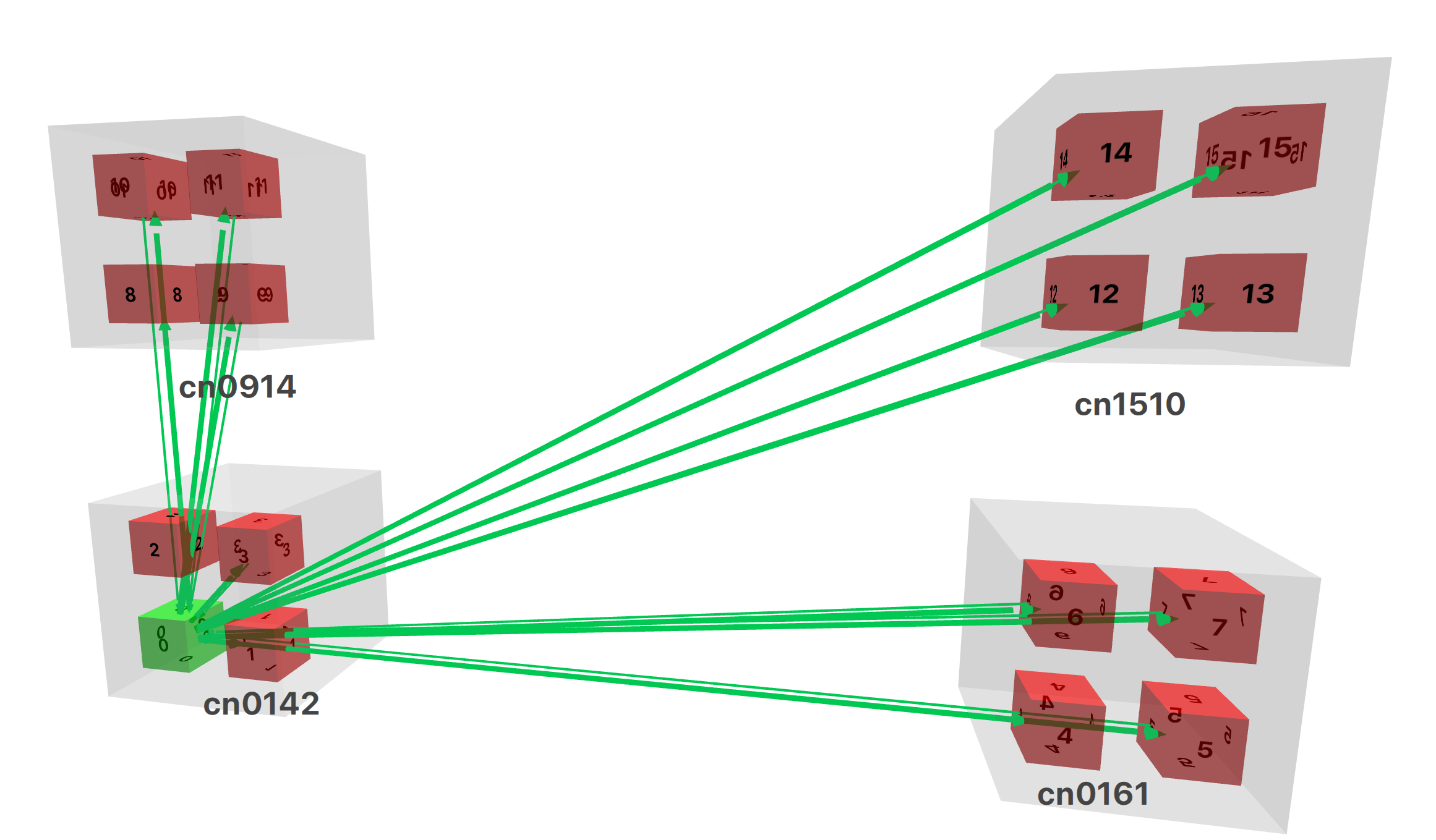}
  \caption{Flat}
\end{subfigure}
\hfill
\begin{subfigure}[t]{\figsize{0.42}{0.49}\textwidth}
  \centering
  \includegraphics[width=\textwidth]{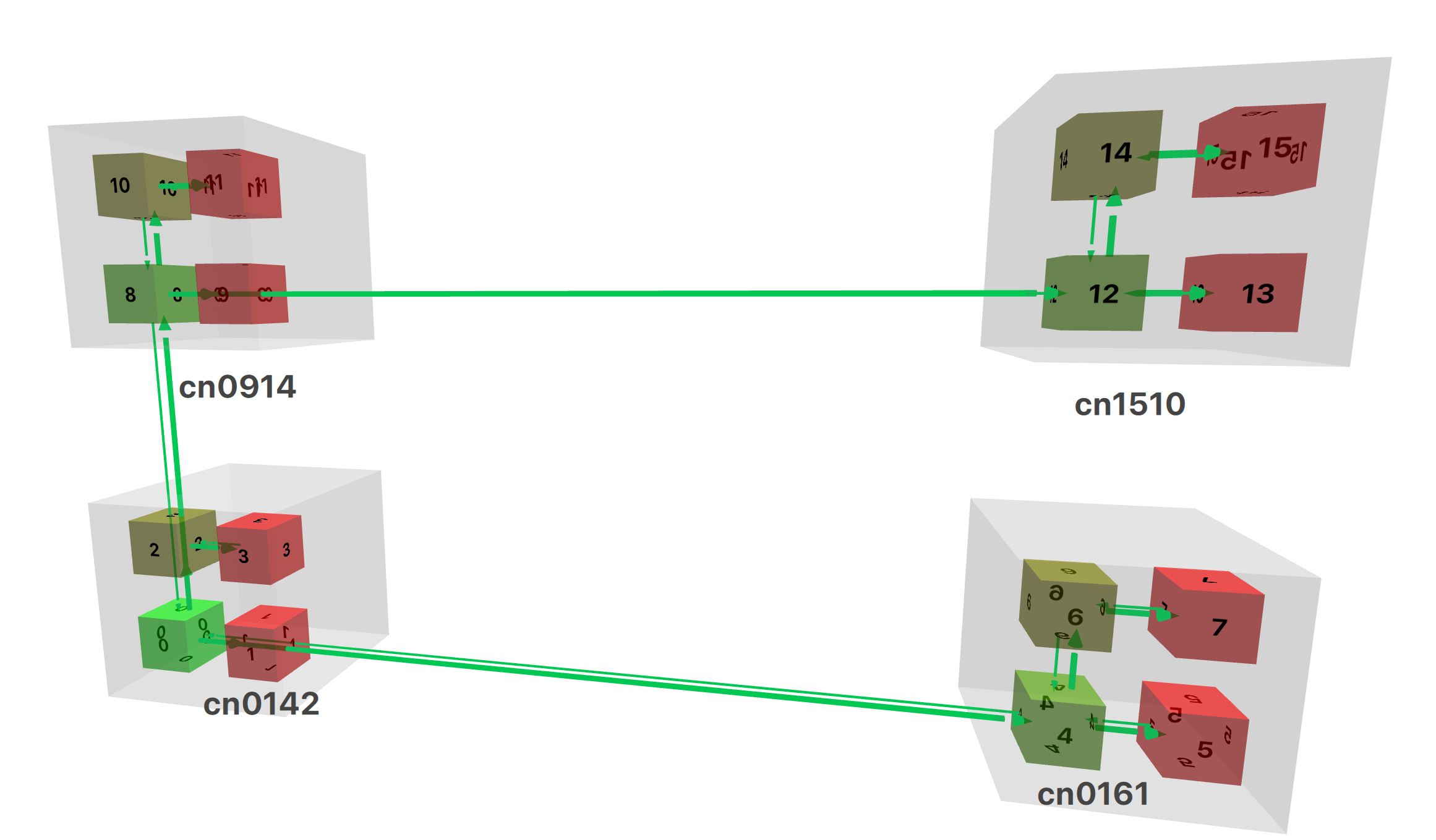}
  \caption{Hierarchical (arity 2)}
\end{subfigure}
\caption{EvaHPX: 3D view of one broadcast on Otus (64\,KiB, 16 localities on 4 nodes, run~1, broadcasts 52 and 123), sends only. Glass cubes: nodes. Numbered cubes: localities (green: sent more, red: received more). Thick lines: data. Thin lines: requests.{} Full resolution: \figlink[(a)]{otus_tree3d_flat16}, \figlink[(b)]{otus_tree3d_hier16}.}
\label{fig:tree3d}
\end{figure}

Unlike the other views, the 3D view maps every locality to the node it is bound to, so that MPI communication inside and between nodes becomes visible at a glance.
In the style of EduMPI GUI~\owncite{roth2026interactive}, every node is a glass cube with its localities as numbered cubes inside (Figure~\ref{fig:tree3d}).
Lines show sends and receives, and the cubes are colored by their send/receive ratio, their maximum send or receive ratio, or the arrival of their data.
A click on a cube shows what the locality sent and received, when its data arrived, and its parent and children.
In the flat broadcast of Figure~\ref{fig:tree3d}, locality~0 sends to all 15 others, and 12 of these lines cross between nodes.
In the hierarchical broadcast, only three of the 15 hops cross between nodes, one into each other node (all runs: Section~\ref{sec:intrainter}).

\subsection{Cost of Measuring}
\label{sec:cost}

We measured the cost of the recording on Otus in a worst case that only communicates: 1000 broadcasts of \SI{64}{KiB} without a barrier on 48 localities on four nodes, timed at the root, ten interleaved runs per configuration.
Because stalled sends (Section~\ref{sec:stalledsend}) slow down single broadcasts, we compare medians.
Compared with pure HPX on the stock Open MPI of the cluster, the full recording costs 23\,\% for the flat and 6\,\% for the hierarchical broadcast.
Almost all of it comes from the measuring MPI and the patched HPX, and switching on the parcel log adds only 3\,\% for the flat and less than 1\,\% for the hierarchical broadcast.
The flat broadcast is the worst case: its root receives 47 requests and sends 47 data parcels in about \SI{300}{\micro\second} and does nothing else, so the \SI{66}{\micro\second} that the recording adds per broadcast weigh heavily.
The mean of the hierarchical broadcast rises by only 1\,\%.
Absolute times of a trace should nevertheless not be compared with unmeasured runs.

\subsection{Implementation and Availability}
\label{sec:availability}

EvaHPX consists of the HPX patch, the measuring EduMPI as a source archive with an install script, a merge tool, a launcher, and a standalone viewer (Qt) for Linux, macOS, and Windows.
Without a database or root rights, a run can be made on any cluster and analyzed on a laptop.
The chain was tested on Otus with Slurm and Open MPI with UCX.
EvaHPX is open source (version 0.0.5).

\section{Evaluation: Collectives of HPX}
\label{sec:collectives}

In this section, we present a comparative evaluation of the flat and hierarchical broadcasts.
Section~\ref{sec:setup} describes the setup, Sections \ref{sec:flatvshier}--\ref{sec:intrainter} contain the analysis, and Section~\ref{sec:othercollectives} takes a brief look at the other collectives.

\subsection{Setup}
\label{sec:setup}

We ran all measurements on the HPC cluster Otus\footnote{{\scriptsize\url{https://pc2.uni-paderborn.de/go/otus}}}, whose nodes have two AMD EPYC 9655 processors with 192 cores in total and are connected via InfiniBand NDR.
We used HPX 2.0.0 with the MPI parcelport and the parcel log of EvaHPX 0.0.5 on EduMPI, which is based on Open MPI 5.0.11 with UCX.
Our test program broadcasts \SI{64}{KiB} from locality~0 200 times, with a barrier after every broadcast to prevent overlap.
Every configuration ran five times with tracing active, and we discard the first 50 broadcasts of a run as warm-up.

Since an Otus node has many more cores than a locality with four HPX threads needs, the number of localities per node is a choice.
Benchmarks of collectives place many localities on a node, while HPX applications often run one or two localities per node with many threads~\cite{yan2025commneeds}.
Our main configurations place 12 and 24 localities per node (48 localities on 4 nodes and 192 on 8 nodes), with consecutive locality numbers on the same node.
We also ran 4 and 8 localities per node (16 localities on 4 nodes and 64 on 8 nodes).

\subsection{Flat Versus Hierarchical}
\label{sec:flatvshier}

Both variants send the same messages, one request and one reply per receiver, but the hierarchical communicator changes who sends the replies (Section~\ref{sec:hpxbcast}, Table~\ref{tab:bcast}).
\begin{table}[!b]
\caption{EvaHPX on the broadcast of \SI{64}{KiB} on Otus, flat and hierarchical (arity 2).
Senders of data and largest fan-out: tree view. Inter-node messages: 3D view.
Critical path: shares of waiting at the root or parent and of MPI, mean over all broadcasts after the warm-up. The rest is HPX preparation and, in the hierarchical variant, a forwarding locality waiting for the request of its child.
Time: median per broadcast, mean of five runs.}
\label{tab:bcast}
\centering
\footnotesize
\setlength\tabcolsep{4pt}
\begin{tabular}{llrrrrrr}
\toprule
 & & & & Inter-node & \multicolumn{2}{c}{Critical path} & Time \\
\cmidrule(lr){6-7}
Localities & Variant & Senders & Fan-out & messages & Waiting & MPI & (ms) \\
\midrule
48 on 4 nodes & flat & 1 & 47 & 77\,\% & 57\,\% & 17\,\% & 1.64 \\
 & hier. & 16 & 6 & 6\,\% & 5\,\% & 50\,\% & 0.21 \\
192 on 8 nodes & flat & 1 & 191 & 88\,\% & 63\,\% & 9\,\% & 3.29 \\
 & hier. & 64 & 8 & 4\,\% & 2\,\% & 39\,\% & 0.83 \\
\midrule
16 on 4 nodes & flat & 1 & 15 & 80\,\% & 50\,\% & 33\,\% & 0.13 \\
 & hier. & 8 & 4 & 20\,\% & 4\,\% & 69\,\% & 0.12 \\
64 on 8 nodes & flat & 1 & 63 & 89\,\% & 40\,\% & 26\,\% & 0.62 \\
 & hier. & 32 & 6 & 11\,\% & 1\,\% & 70\,\% & 0.60 \\
\bottomrule
\end{tabular}
\end{table}
In the flat variant, the root loses its time by waiting, not in MPI: the last request waits at the root for about half of the critical path, and MPI takes only a small share, as in Figure~\ref{fig:flat}.
With 4 and 8 localities per node, the root still serves its 15 or 63 receivers in about the time the hierarchical variant needs for its hops, so both are about equally fast.
With 12 and 24 localities per node, the root becomes the bottleneck, and the flat broadcast is on average four to eight times slower.
In the hierarchical variant, a third to half of the localities forward the data, the fan-out drops to at most 8, and waiting almost disappears from the critical path.
Instead, the data pass through four or five hops, so MPI takes the largest share, as in Figure~\ref{fig:tree}.
The flat runs on 48 and 192 localities vary strongly, and only the timeline reveals why (Section~\ref{sec:stalledsend}).

\subsection{Case Study: A Stalled Send Inside MPI}
\label{sec:stalledsend}

\begin{figure}[!ht]
\centering
\includegraphics[width=\textwidth]{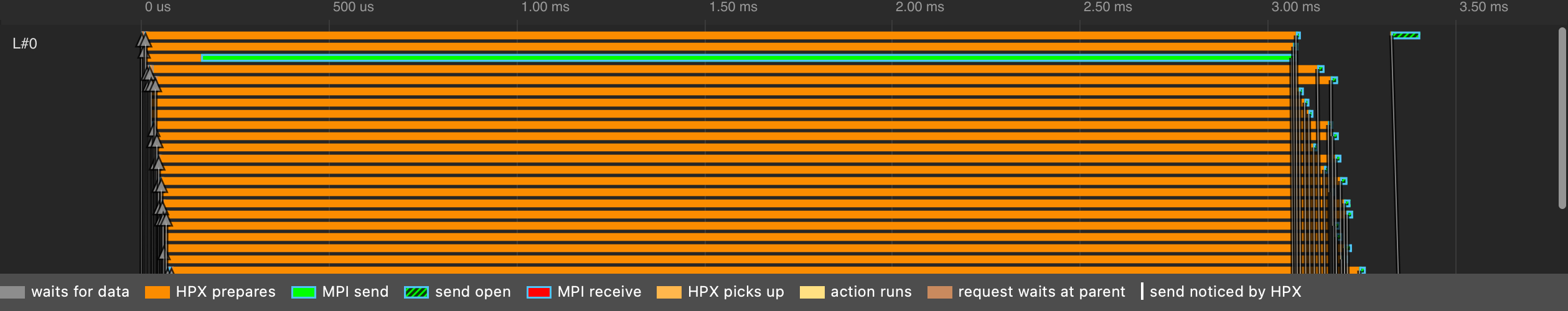}
\caption{EvaHPX: slow flat broadcast on Otus (64\,KiB, 48 localities on 4 nodes, broadcast 99 of run~2, \SI{3.6}{ms}), upper rows of the root. One \texttt{MPI\_Isend} (green) lasts almost \SI{3}{ms}, and the other data parcels wait in HPX (orange).\fullres{otus_flat48_slow_timeline_short}}
\label{fig:stalled}
\end{figure}

The flat runs on 48 localities in Table~\ref{tab:bcast} fall into fast runs (about \SI{0.47}{ms} per broadcast) and slow runs (about \SI{3.4}{ms}).
In a slow broadcast (Figure~\ref{fig:stalled}), one call of \texttt{MPI\_Isend} at the root lasts almost \SI{3}{ms}, and the other data parcels wait in HPX until it returns.
The critical path consists almost only of HPX preparation and thus points to HPX, while the timeline of all parcels shows that the time is lost in MPI.
Although \texttt{MPI\_Isend} is nonblocking and is meant to return immediately, a stalled call holds the data at the root.
In the five runs, the 226 broadcasts that take longer than \SI{2}{ms} spend about 90\,\% of their time in the send calls of the root, 141 of them with at least one call longer than \SI{1}{ms}.
In each such call, the receiver had posted its receive within \SI{25}{\micro\second}, but the send completes and the data arrive only after the call has returned, a median of \SI{8}{\micro\second} later, as quickly as after a normal call.
The time is thus lost inside the call, not in the transfer and not at the receiver.
Such slow broadcasts also occur without EvaHPX and disappear when UCX sends the \SI{64}{KiB} without its rendezvous protocol.
EvaHPX thus locates the delay inside MPI, while its cause inside UCX remains open.

\subsection{Inside a Node and Between Nodes}
\label{sec:intrainter}

The flat variant sends most of its messages between nodes, the hierarchical one only a few (Table~\ref{tab:bcast}, Figure~\ref{fig:tree3d}).
This advantage depends on the placement: the hierarchical communicator groups neighboring locality numbers, and \texttt{mpirun} places them on the same node.
With a round-robin placement (\texttt{-{}-map-by node}), the hierarchical broadcast on 16 localities sent 12 of its 15 hops between nodes, as many as the flat one, but its time stayed at \SI{0.12}{ms}, since a hop between nodes took only about \SI{6}{\micro\second} longer.
The 3D view thus reveals a dependence that the times alone hide.

\subsection{Other Collectives}
\label{sec:othercollectives}

We traced every collective of HPX once flat and once hierarchical (arity 2) on 48 localities on four nodes.
Every flat variant sends 94 messages per call (the pairwise all-to-all 2256), one locality sends up to 47 of them, and 77\,\% cross between nodes.
In the hierarchical variants, the fan-out drops to 6 and the share between nodes to 5 to 6\,\%.
The hierarchical variants trade messages for fan-out: the collectives that consist of two steps (all-reduce, all-gather, the scans, the barrier, and the all-to-all) send 186 to 188 messages per call instead of 94.
\section{Discussion}
\label{sec:discussion}

In an AMT runtime, the program contains no send or receive operation that a developer could inspect when it performs poorly.
The cause of a slow collective can only be inferred, and it may lie in the network, in the AMT runtime, or in the algorithm.
EvaHPX replaces this inference by observation.
The flat broadcast shows a pattern that the source code hides: it loses its time waiting at the root, not in MPI (Section~\ref{sec:flatvshier}).
Without the split into HPX and MPI, a slow broadcast could easily be attributed to the network.
The stalled send of Section~\ref{sec:stalledsend} shows the opposite error: there, the critical path points to HPX, and only the view of all parcels reveals a call inside MPI.

For AMT runtime developers, the views make the consequences of a design decision observable in an actual run.
The 3D view shows where the hops go, and the tree view how many messages each step sends (Section~\ref{sec:othercollectives}).
From such a picture, a developer can see which step causes a wait and whether another arity or placement would move hops from the network into a node.

For users of an AMT runtime, EvaHPX opens a black box: it shows what happens to their data, which messages a collective sends, and where the time goes.
Users can thus choose between the flat and the hierarchical communicator, its arity, and the number of localities per node based on what they observe, even though their programs contain no explicit messages.
This gains importance as code is increasingly written with the help of large language models, because an observed pattern gives a concrete basis for an instruction.
Our runs on one cluster demonstrate what becomes observable rather than final figures.

Finally, a message-level view needs little support from the AMT runtime: events at the points where a message is created, noticed, received, and completed.
Together with a recording inside the transport, they suffice to split the time of a message.
The MPI side of EvaHPX is already independent of HPX (Section~\ref{sec:amtmode}), so another AMT runtime on MPI, such as Charm++~\cite{kale1993charm} or PaRSEC~\cite{bosilca2013parsec}, would need these four events and merge rules for its own message format.
An AMT runtime on one-sided MPI, such as ItoyoriFBC~\cite{lahnor2026taskbench}, would also require adapting the recording of EduMPI to one-sided communication, and the LCI and GASNet parcelports of HPX would need a recording inside their own library.

\subsection{What EvaHPX Shows About HPX}
\label{sec:lessons}

EvaHPX shows both what HPX already does well and which facilities it still lacks (Table~\ref{tab:lessons}).

\begin{table}[!t]
\centering
\caption{What EvaHPX shows about HPX: what the runtime already provides and what is still missing.}
\label{tab:lessons}
\scriptsize
\renewcommand{\arraystretch}{1.1}
\setlength\tabcolsep{4pt}
\begin{tabularx}{\textwidth}{@{}>{\raggedright\arraybackslash}X
                               >{\raggedright\arraybackslash}X
                               >{\raggedright\arraybackslash}X
                               l@{}}
\toprule
Observation & HPX already provides & Still missing & Sect. \\
\midrule
Hierarchical broadcast 4--8$\times$ faster at 12--24 localities per node
  & Hierarchical communicator with any root and selectable arity
  & Choice of variant and arity by localities per node, not by site count
  & \mbox{\ref{sec:flatvshier}} \\ \addlinespace[1pt]
Last request waits 40--63\,\% of the flat critical path at the root
  & Reply created as soon as the request arrives
  & Reply sent once the root has the data, not after all sites checked in; parallel replies
  & \mbox{\ref{sec:hpxbcast}} \\ \addlinespace[1pt]
4--6\,\% of hierarchical messages cross nodes, but only with block placement
  & Tree of neighboring locality numbers
  & Tree built from the node of each locality
  & \mbox{\ref{sec:intrainter}} \\ \addlinespace[1pt]
Two-step collectives send 186--188 instead of 94 messages
  & Every collective in a hierarchical variant
  & Single-phase algorithms (e.g., recursive doubling)
  & \mbox{\ref{sec:othercollectives}} \\ \addlinespace[1pt]
MPI takes a small share of the flat critical path; one stalled \texttt{MPI\_Isend} delays later parcels
  & Lean, nonblocking MPI parcelport
  & Duration of each transport send call in tracing or counters
  & \mbox{\ref{sec:stalledsend}} \\ \addlinespace[1pt]
Unmodified parcelport observable from inside MPI
  & Collectives built from parcels; point-to-point only
  & Parcel identifier in the transport header; chunk-to-parcel mapping
  & \mbox{\ref{sec:approach}} \\ \addlinespace[1pt]
Parcel log adds 3\,\% (flat) and $<$1\,\% (hier.)
  & Parcel identifier; send, receive, and schedule events with three backends
  & Creation and action-end events; file backend; aligned clocks
  & \mbox{\ref{sec:approach}}, \mbox{\ref{sec:cost}} \\ \addlinespace[1pt]
Collectives grouped by action name and pauses
  & Generation counter per communicator
  & Communicator and generation in the parcel
  & \mbox{\ref{sec:approach}} \\ \addlinespace[1pt]
HPX picks up a parcel \SI{1}{\micro\second} after its arrival (median), up to \SI{0.43}{ms} (99th percentile) at a busy root
  & Several header receives kept posted
  & Report of the arrival time, or completion without polling
  & \mbox{\ref{sec:presentation}} \\
\bottomrule
\end{tabularx}
\end{table}

\paragraph{Strengths.}
Several design decisions of HPX made EvaHPX possible in the first place.
Because HPX builds its collectives from parcels instead of calling MPI collectives, every message of a collective is an ordinary parcel that the runtime can name and time, and the same collectives run on every parcelport.
The MPI parcelport uses only nonblocking point-to-point calls on a multithreaded MPI, so a recording inside the MPI library observes it without any change to the parcelport.
HPX already gives every parcel an identifier (with \texttt{HPX\_WITH\_PARCEL\_PROFILING}) and reports when it is sent, received, and scheduled through a tracing layer with backends for Tracy, APEX, and Intel VTune.
The parcel log of EvaHPX builds on these points and adds only 3\,\% to the flat and less than 1\,\% to the hierarchical broadcast (Section~\ref{sec:cost}).
The measurements also speak for the runtime itself.
MPI takes only a small share of the flat critical path, so the parcelport adds little on top of the network.
The stall of Section~\ref{sec:stalledsend} lies inside the MPI library, not in HPX.
The hierarchical communicator of version 2.0.0 does what it was built for: it removes the wait at the root from the critical path, makes the broadcast four to eight times faster with many localities per node, and keeps all but 4 to 6\,\% of its messages inside a node.
It already falls back to the flat variant below a number of sites (16 by default), and any site can be its root.

\paragraph{Gaps.}
Other observations point to facilities that HPX does not offer yet.
The flat broadcast uses the generic synchronization of the HPX communicator, whose finalizer runs only after all sites have checked in, although the data come from the root alone.
The communicator then completes the waiting receivers one after another on the thread that released them.
The fallback to the flat variant depends on the number of sites, while Table~\ref{tab:bcast} shows that the number of localities per node decides which variant is faster: on 64 localities the two are equally fast, on 48 the hierarchical one is eight times faster.
The tree follows the locality numbers and the arity, not the nodes, so its advantage inside a node holds only while the launcher places neighboring localities together (Section~\ref{sec:intrainter}).
On the observability side, the parcel identifier travels inside the serialized parcel and not in the header of the MPI parcelport, so a tracer inside the transport cannot see it, and the merge has to match parcels by size, header bytes, and time.
The creation of a parcel and the end of its action are not reported, no tracing backend writes the events to a file, and parcels name neither their communicator nor the generation of their collective.
The performance counters of the parcelport (\texttt{/parcels/count}, \texttt{/data/time}, \texttt{/serialize/time}) sum over a locality and cannot attribute a slow broadcast to a single send call.
Since HPX already has the identifier and the tracing layer, closing these gaps would make the parcel patch of EvaHPX unnecessary and the merge exact.

\FloatBarrier

\section{Conclusion and Future Work}
\label{sec:conclusion}
AMT runtimes hide when and how data moves, so it is hard to tell whether time is lost in the AMT runtime itself or in its transport.
We extended EduMPI to multithreaded AMT runtimes and presented EvaHPX, which links HPX parcels to their MPI messages, splits the time of each parcel between HPX and MPI, and shows critical paths.
For the flat and hierarchical collectives of HPX, it shows when the flat root becomes the bottleneck and when time is lost inside MPI.

In future work, we will use EvaHPX to analyze more and larger HPX applications and evaluate the overhead of the recording on them.
We will also extend EvaHPX to the LCI and GASNet parcelports of HPX and to other AMT runtimes such as Charm++, PaRSEC, and ItoyoriFBC.

\begin{credits}
\subsubsection*{\ackname}

  This research was partially funded by the Deutsche Forschungsgemeinschaft (DFG, German Research Foundation) under project numbers~512078735 and~558599020.
  The authors gratefully acknowledge the computing time made available to them on the high-performance computer Otus at the NHR Center Paderborn Center for Parallel Computing (PC2).
  This center is jointly supported by the Federal Ministry of Research, Technology and Space and the state governments participating in the National High-Performance Computing (NHR) joint funding program.

  \subsubsection*{\discintname}
  The authors have no competing interests to declare that are relevant to the content of this article.

  \subsubsection*{Use of AI Tools.}
  The authors used Claude Opus 5.5 and Claude Fable 5.2 (Anthropic) to polish the language and take full responsibility for all content.

\end{credits}

\global\advance\textheight 3\baselineskip

\end{document}